\documentclass[acmsmall,nonacm]{acmart}
\renewcommand\footnotetextcopyrightpermission[1]{}
\usepackage{mathtools}
\usepackage{enumitem}
\usepackage{tikz}
\usetikzlibrary{positioning}

\newcommand{\F}{\mathbb{F}_2}
\newcommand{\Z}{\mathbb{Z}}

\newcommand{\Tr}{\mathcal{T}}
\newcommand{\Sym}{S}
\newcommand{\Pairs}{\mathcal{P}}
\newcommand{\Offs}{\mathrm{Off}}
\newcommand{\ok}{\mathrm{ok}}
\newcommand{\view}{\mathrm{view}}
\newcommand{\Byz}{\mathrm{Byz}}
\newcommand{\CA}{\mathrm{Cov}}
\newcommand{\Lam}{\Lambda}
\newcommand{\st}{\star}

\AtEndPreamble{\theoremstyle{acmdefinition}\newtheorem{remark}[theorem]{Remark}\newtheorem*{question}{Question 1.7 of~\cite{GrunauRozhonBrandt22}}}

\begin{document}

\title{Constant-Time Solvability of Locally Checkable Problems on Trees Is Undecidable}
\subtitle{and so is the Solvability of Synchronous Byzantine Tasks with Five Processes}

\author{Danil M. Reznik}
\affiliation{\institution{Independent researcher}\country{Russia}}
\email{danil_reznik@internet.ru}

\begin{abstract}
A central open problem in the complexity theory of locally checkable labeling (LCL) problems, stated as
Question~1.7 by Grunau, Rozho\v{n}, and Brandt (PODC 2022), asks whether it is decidable if a given LCL can be
solved in a constant number of rounds on bounded-degree trees. We answer this question negatively: it is undecidable whether an LCL has deterministic LOCAL
complexity $O(1)$ on trees of maximum degree~$3$, even for LCLs without input labels. Degree~$3$ is the smallest degree
bound for which this holds. The reduction is from the nilpotency problem of one-dimensional cellular automata. As an intermediate
step we use an LCL with inputs on the grid $\Z^2$ whose constant-time solvability is equivalent to nilpotency
(undecidability of constant-time solvability on grids goes back to Naor and Stockmeyer), and then lift grid inputs to
the Cayley tree of the free group $\F$ along its abelianization. On lifted inputs, every constant-radius rule is
automatically constant on the fibers of the abelianization map, so it simulates a grid rule. The main difficulty is to
keep the constant-time upper bound valid on the inputs that are \emph{not} lifts. We solve it with auxiliary output
colors chosen by the solver itself. On lifted inputs, equivariance makes these colors consistent automatically. On
arbitrary inputs, a proper coloring with a bounded palette certifies agreement of arbitrarily deep input views, while
the checker keeps a fixed radius. Finally, we encode the inputs into the shape of the tree.

As an application, we show that the solvability of finite tasks by deterministic synchronous protocols tolerating
Byzantine failures, with an unbounded number of rounds, is undecidable already for $n=5$ processes and $f=3$ faults.
Thus no algorithm can decide, given a finite specification, whether a fault-tolerant protocol for it exists, even in
this restricted synchronous setting with a constant number of processes. By contrast, solvability is decidable
for $n>3f$ and for every fixed number of rounds. The application uses an exact round-preserving
characterization of Byzantine solvability by rules on covering graphs of the complete graph~$K_n$.
\end{abstract}


\maketitle

\section{Introduction}

\paragraph{LCL problems and the decidability program.}
Locally checkable labeling (LCL) problems, introduced by Naor and Stockmeyer~\cite{NaorStockmeyer95}, are graph
problems on bounded-degree graphs whose solutions can be verified by checking constant-radius neighborhoods. Examples
are vertex coloring, maximal independent set, and sinkless orientation. Over the last decade, the possible
deterministic and randomized LOCAL complexities of LCLs have been classified on many graph classes; see, e.g.,
\cite{ChangPettie19,Chang20trees,BalliuEtAl21rooted,GrunauRozhonBrandt22} and the references therein. LCLs on trees have
also been studied from the viewpoint of descriptive combinatorics~\cite{Bernshteyn23,BCGGRV22}. Restricted formalisms for
LCLs are as expressive as general ones above the symmetry-breaking region~\cite{CrucianiEtAl26}; our results concern
the constant-time region itself. A second, more
ambitious goal is \emph{automation}: given the finite description of an LCL, decide its complexity class and, if
possible, synthesize an optimal algorithm. On general graphs, and even on grids, this is impossible: Naor and
Stockmeyer showed that it is undecidable whether an LCL can be solved in constant time~\cite{NaorStockmeyer95}, and
Brandt et al.\ obtained further undecidability results on toroidal grids~\cite{BrandtEtAl17grids}. On paths and cycles,
the complexity of an LCL is decidable, also with inputs~\cite{BalliuEtAl19paths,ChangStudenySuomela20}. On rooted
regular trees without inputs, it is decidable as well~\cite{BalliuEtAl21rooted}, and the polynomial regime is understood on
unrooted trees~\cite{Chang20trees,BalliuEtAl22regular}.

Below $\Theta(\log n)$ on unrooted trees, however, decidability has remained wide open. Grunau, Rozho\v{n}, and
Brandt~\cite{GrunauRozhonBrandt22} singled out the following question as ``a major open problem in the complexity
theory of LCLs'':

\begin{question}
Is it decidable whether a given LCL can be solved in constant time on (constant-degree) trees?
\end{question}

They note that constant-time solvability is semidecidable and that, as far as known, no undecidability results exist on
trees~\cite[Section 1.4]{GrunauRozhonBrandt22}. The question is still listed as open in recent
work~\cite{BalliuEtAl22regular,BalliuEtAl23avg,BrandtKuhnParsaeian25}. In~\cite{GrunauRozhonBrandt22}, LCLs may depend on input labels
by default: an \emph{LCL without inputs} is the special case in which correctness does not depend on input labels.

\paragraph{Our main result.}
We resolve Question~1.7 negatively.

\begin{theorem}\label{thm:main}
There is no algorithm that decides, given an LCL $\Pi$ without input labels, whether $\Pi$ can be solved in $O(1)$
rounds by a deterministic LOCAL algorithm on all (unrooted) trees of maximum degree~$3$. The degree bound~$3$ is the
smallest possible, since trees of maximum degree~$2$ are paths, where the question is decidable. Moreover, the LCLs
produced by the reduction always have complexity either $O(1)$ or $\Theta(\log^*n)$, so the problem stays undecidable
under the promise that one of the two holds (Theorem~\ref{thm:dichotomy}).
\end{theorem}

The theorem does not depend on modelling details: the constant-time algorithms built in our proofs neither need to
know $n$ nor use identifiers in a non-computable way, while the lower-bound direction applies to arbitrary
(possibly non-computable) algorithms that know~$n$.

The reduction is computable and maps a cellular automaton $\delta$ to an input-free LCL $\Lam^*_\delta$ such that
$\Lam^*_\delta$ has complexity $O(1)$ if and only if $\delta$ is nilpotent. On the way, we obtain the same statement
for an LCL $\Lam_\delta$ with inputs on trees of maximum degree~$4$ (Theorem~\ref{thm:inputs}). Nilpotency of one-dimensional cellular
automata is undecidable by Kari~\cite{Kari92}, even for automata with a spreading state~\cite{GuillonRichard10}.
Since $O(1)$-solvability is semidecidable, the set of LCLs with constant complexity is recursively enumerable but not
recursive. Hence no sound proof system whose set of proofs is recursively enumerable can certify \emph{all}
$\omega(1)$ lower bounds for LCLs on trees.
In particular, the program of characterizing constant-time solvability through finitely checkable
``certificates'' (successful for paths and cycles~\cite{BalliuEtAl19paths} and for rooted trees without
inputs~\cite{BalliuEtAl21rooted}) cannot be completed for unrooted trees, even for LCLs without inputs.

\paragraph{Application: undecidability of Byzantine task solvability.}
A \emph{finite task} for $n$ processes specifies, for every set $C$ of at least $n-f$ processes, which output vectors
are acceptable for the processes in $C$ given their inputs. In the synchronous model with $f$ Byzantine processes,
where channels identify the sender and messages are not signed, the question is whether \emph{some} deterministic
protocol, running \emph{some} finite number of rounds, solves the task. For $n>3f$, solvability is
decidable by an interactive-consistency argument (Proposition~\ref{prop:ngt3f}). For $n\le 3f$, impossibility proofs
are usually based on covering arguments~\cite{FLM86}. Our second result shows that this regime contains
undecidable cases.

\begin{theorem}\label{thm:byz}
It is undecidable whether a finite task for $n=5$ processes is solvable by a deterministic synchronous protocol
tolerating $f=3$ Byzantine failures. More generally, solvability is undecidable for every $n\ge 5$ and every $f$
with $n-\beta(n)\le f\le n-1$, where $\beta(n)=2\lfloor n/5\rfloor+[\,n\equiv4\pmod 5\,]$.
\end{theorem}

We expect undecidability to extend to all $n\ge4$ with $n-f\le\mu(n)$, where $\mu(n)=\lfloor n/2\rfloor$ for
$n\not\equiv2\pmod4$ and $\mu(n)=n/2-1$ otherwise; we only sketch this extension (Remark~\ref{rem:half}) and do not claim
it here.

Undecidability of distributed task solvability has been known in the \emph{asynchronous} wait-free
model~\cite{GafniKoutsoupias99,HerlihyRajsbaum97}, and synthesis of distributed reactive systems is undecidable for
temporal specifications~\cite{PnueliRosner90}. Theorem~\ref{thm:byz} differs from both. The model is synchronous,
the specification is a one-shot input-output relation, and the number of processes is a constant. Undecidability
stems from a single unbounded parameter: the number of rounds. For every fixed number of rounds, solvability is
decidable (Proposition~\ref{prop:fixed}). Together with decidability for $n>3f$ (Section~\ref{sec:contrast}), this
sharpens the boundary of what an automatic ``protocol designer'' can achieve for
Byzantine tasks.

The bridge between the two results is an exact, round-preserving characterization of Byzantine solvability by
rules on covering graphs of $K_n$ (Theorem~\ref{thm:cover}). It refines covering arguments in the style of Fischer,
Lynch, and Merritt~\cite{FLM86} into an equivalence. For $n=5$, the universal cover of $K_5$ is the Cayley tree of
$\F$, and its vertex colors are determined by the abelianization. Hence the lower bound for the Byzantine reduction follows directly from the grid part of the construction, while
the upper bound uses the full Theorem~\ref{thm:lift} with self-certifying colors (Section~\ref{sec:byz}).

\paragraph{Technique.}
We work on a single infinite object: the $4$-regular Cayley tree $\Tr$ of the free group $\F=\langle a,b\rangle$ with
arbitrary input labels. There, a constant-time algorithm is an equivariant rule of finite radius. For the LCLs we
construct, constant-time solvability on finite trees is equivalent to the existence of such a rule
(Section~\ref{sec:trees}).
Our proof proceeds in four steps.
\begin{enumerate}[leftmargin=*]
\item \emph{A grid problem.} We define an LCL $G_\delta$ with inputs on $\Z^2$. Rows of input letters are copied,
and above them the solution must run the cellular automaton $\delta$. Then $G_\delta$ has a constant-radius rule
iff $\delta$ is nilpotent (Section~\ref{sec:grid}).
\item \emph{Lifting.} Let $q\colon\F\to\Z^2$ be the abelianization. For a grid input $z$, the input $z\circ q$
on $\Tr$ is constant on the fibers of $q$. Any equivariant rule produces fiber-constant outputs on such inputs and
therefore simulates a grid rule. This transfers the lower bound.
\item \emph{Self-certifying colors.} The upper bound must hold on all inputs on $\Tr$, including those that are far
from being lifts. A naive simulation of the grid rule fails there: copies of the same grid cell carry different
inputs, and the checker cannot detect the inconsistency, because it may lie arbitrarily deep in the cone of the
checked vertex. We add an output color from a palette of constant size $\nu+1$ and let the checker compare colors
of a fixed finite set of pairs of tree vertices that represent the same grid cell. On lifts, these colors coincide
automatically by equivariance, so the lower bound survives. On arbitrary inputs, the solver chooses the colors
as a proper coloring of a bounded-degree ``conflict graph''. Two compared vertices are adjacent in this graph when
their input views up to a depth~$M$ differ, where $M$ depends on the nilpotency time. Equal colors then certify equal
views of depth $M$, which is exactly what the simulation needs. Meanwhile the checker keeps a fixed radius,
independent of~$M$ (Section~\ref{sec:lift}).
\item \emph{Removing the inputs.} Following the idea of Balliu et al.~\cite[Section~3.8]{BalliuEtAl19paths}, we encode
the inputs and the four edge directions of $\Tr$ into the shape of a tree of maximum degree~$3$: every vertex of $\Tr$
becomes a small ``block'' whose arm lengths encode its role and input. The encoding is decoded locally, and wrongly
encoded parts simply switch the constraints off (Section~\ref{sec:noinput}).
\end{enumerate}

\paragraph{Why the solver cannot cheat with the colors.}
A natural objection is that the solver might choose colors that violate the color condition everywhere. Then every
star vertex is ``excused'' and may output~$0$, which would make the problem trivial. This is impossible on lifted
inputs. A constant-radius rule is equivariant, and on a lift $z\circ q$ two vertices representing the same grid cell
have identical views. Hence they receive identical colors, \emph{whatever} the rule does, and the color condition holds
automatically. On finite trees with identifiers, the same conclusion follows because identifiers can be removed
without breaking equivariance (Lemma~\ref{lem:local2rule}). So, in constant time, the colors can only help the solver on inputs that
are not lifts, and those inputs are exactly where the solver needs help. With symmetry breaking the situation is
different: in $O(\log^*n)$ rounds the solver can color the vertices so that every compared pair receives different
colors, which switches all checks off. This is why the problems we construct always have complexity $O(\log^*n)$, and
why our result is precisely about the boundary between $O(1)$ and $\Theta(\log^*n)$.

\paragraph{Organization.}
Section~\ref{sec:prelim} gives definitions. Section~\ref{sec:grid} treats the grid problem, Section~\ref{sec:lift}
the lifted problem on $\Tr$, Section~\ref{sec:trees} the transfer to finite trees with inputs
(Theorem~\ref{thm:inputs}), and Section~\ref{sec:noinput} the removal of inputs and the proof of Theorem~\ref{thm:main}. Section~\ref{sec:byz} proves Theorem~\ref{thm:byz}, Section~\ref{sec:contrast} discusses the
decidable cases, and Section~\ref{sec:open} lists open problems. Deferred proofs are in the appendix.

\section{Preliminaries}\label{sec:prelim}

\paragraph{LOCAL and LCLs.}
We use the deterministic LOCAL model as in~\cite[Definition 2.1]{GrunauRozhonBrandt22}. The input is an $n$-node
graph; nodes know $n$, have unique identifiers from a polynomial range and port numbers, and may carry input labels
on nodes and half-edges. A $t$-round algorithm is a function, parameterized by $n$, from the $t$-hop neighborhood of a
node to its output. An LCL $\Pi$ is given by finite input and output alphabets, a constant checking radius $\rho$,
and a finite set of allowed labeled $\rho$-neighborhoods. It has complexity $O(1)$ on a graph class if some algorithm
with a constant number of rounds, independent of $n$, solves it on all graphs of the class.

\paragraph{The free group and its Cayley tree.}
Let $\F$ be the free group on $\{a,b\}$ and $\Sym=\{a,a^{-1},b,b^{-1}\}$. The Cayley tree $\Tr$ has vertex set $\F$
and edges $\{g,gs\}$ for $s\in\Sym$. It is the $4$-regular tree, and each edge carries the label $s$ at $g$ and
$s^{-1}$ at $gs$. Write $|w|$ for the reduced word length and $B_r=\{w\in\F:|w|\le r\}$. For an input
$x\colon\F\to I$ and $g\in\F$, the \emph{view of radius $r$} at $g$ is the pattern $u\mapsto x(gu)$, $u\in B_r$.
A \emph{rule of radius $r$} is a map $R\colon I^{B_r}\to O$, applied at every vertex to its view; it is
automatically equivariant under left translations.

\begin{definition}[Normal form $\mathsf{N}$]
A problem in normal form is $\Pi=(I,O,\rho,\mathcal{C})$ with $\mathcal{C}\subseteq (I\times O)^{B_\rho}$. A rule
$R$ \emph{solves} $\Pi$ if for every input $x\in I^{\F}$ and every $g\in\F$, the pattern
$u\mapsto (x(gu),R(\text{view of }gu))$, $u\in B_\rho$, belongs to $\mathcal{C}$. We say $\Pi\in O(1)$ if some
rule of finite radius solves it.
\end{definition}

Equivalently, $\Pi\in O(1)$ iff the subshift of finite type $\{(x,y):\text{all }\rho\text{-patterns in }\mathcal{C}\}$
admits a continuous, shift-equivariant section of its projection onto the full shift $I^{\F}$, by the
Curtis--Hedlund--Lyndon theorem~\cite{CeccheriniCoornaert10}.

\paragraph{Cellular automata.}
A one-dimensional cellular automaton (CA) of radius $1$ over a finite alphabet $A$ is a map
$\delta\colon A^3\to A$. Its global map $\Phi\colon A^\Z\to A^\Z$ is
$\Phi(\xi)_k=\delta(\xi_{k-1},\xi_k,\xi_{k+1})$. A state $0\in A$ is \emph{spreading} if
$\delta(u)=0$ whenever $0$ occurs in $u$. The CA is \emph{nilpotent} if $\Phi^T(A^\Z)=\{0^\Z\}$ for some $T$.

\begin{theorem}[{Kari~\cite{Kari92}; Guillon and Richard~\cite[Theorem 2.2]{GuillonRichard10}}]\label{thm:kari}
It is undecidable whether a given cellular automaton with a spreading state is nilpotent.
\end{theorem}

The statement in~\cite{GuillonRichard10} is for arbitrary radius. Grouping $s$ consecutive cells into one letter turns a CA of
radius $s$ into a CA of radius $1$ over $A^s$ with the same dynamics up to conjugacy. If $0$ is spreading, then $0^s$ is
spreading for the new automaton, because each cell of the central block sees at least one cell of each of the three
blocks. Nilpotency is preserved in both directions. Hence we may and do assume radius~$1$.

\section{The grid problem}\label{sec:grid}

Fix a CA $\delta$ with spreading state $0$. Let $I=A\sqcup\{\st\}$. For $p\in\Z^2$ let
$p^{(i)}=p+(i,-1)$, $i\in\{-1,0,1\}$, be its three \emph{predecessors} in the row below.

\begin{definition}[$G_\delta$]
An input $z\colon\Z^2\to I$ and an output $Y\colon\Z^2\to A$ are \emph{valid} at $p$ if:
\begin{enumerate}[label=(G\arabic*),leftmargin=*]
\item if $z(p)\in A$, then $Y(p)=z(p)$;
\item if $z(p)=\st$ and the predecessors $p^{(-1)},p^{(0)},p^{(1)}$ do not all have the same \emph{type} ($A$ or
$\st$), then $Y(p)=0$;
\item otherwise $Y(p)=\delta\bigl(Y(p^{(-1)}),Y(p^{(0)}),Y(p^{(1)})\bigr)$.
\end{enumerate}
\end{definition}

Thus a row of $A$-inputs is copied, and above it every row of stars must contain the next configuration of the CA.

\begin{lemma}\label{lem:gridlower}
If $\delta$ is not nilpotent, then for every $r$ there is no family of maps $(F_p)_{p\in\Z^2}$,
$F_p\colon I^{p+B_r}\to A$, such that $Y(p)=F_p(z|_{p+B_r})$ is valid everywhere for every input $z$. Here $B_r$ is
the $\ell_1$-ball. In particular, this holds for translation-invariant rules and for rules that may depend on $p$
modulo a sublattice.
\end{lemma}

\begin{proof}
Let $n=r+1$. Since $\delta$ is not nilpotent, there is $\xi\in A^\Z$ with $\Phi^n(\xi)\neq0^\Z$, and after a shift
$\Phi^n(\xi)_0\neq0$. Let $z_1$ carry $\xi$ in row $-n$ and $\st$ in all other rows, and let $z_2$ carry $0^\Z$ in
row $-n$ and $\st$ elsewhere. The two inputs agree on $B_r(0)$, because row $-n$ is at $\ell_1$-distance at least $n$
from the origin. In any valid output, row $-n$ is copied by (G1). Every star in rows $-n+1,\dots,0$ has predecessors
of a single type, so by (G3) row $-n+k$ equals $\Phi^k$ of row $-n$ on the relevant window. Hence $Y(0)=\Phi^n(\xi)_0\neq0$
for $z_1$, and $Y(0)=0$ for $z_2$ because $0$ is spreading. But $F_0$ sees the same pattern in both cases.
\end{proof}

\section{Lifting the grid problem to the free group}\label{sec:lift}

Let $q\colon\F\to\Z^2$ be the abelianization, $q(a)=(1,0)$, $q(b)=(0,1)$. We encode the predecessors by the words
\[
 p_i=a^ib^{-1}\qquad(i\in\{-1,0,1\}),\qquad q(p_i)=(i,-1).
\]
Products $p_{i_1}\cdots p_{i_\ell}$ are reduced as written, and distinct index sequences give distinct group elements.
Let $\sigma(p_{i_1}\cdots p_{i_\ell})=i_1+\dots+i_\ell$; then
$q(p_{i_1}\cdots p_{i_\ell})=(\sigma,-\ell)$. Let $U=\{p_ip_j\}$ (nine words of length $\le4$) and let
\[
 \Pairs=\{(u,v)\in U^2:\ u\neq v,\ \sigma(u)=\sigma(v)\},\qquad \Offs=\{u^{-1}v:(u,v)\in\Pairs\},\qquad \nu=|\Offs|.
\]
For $(u,v)\in\Pairs$ we have $q(u)=q(v)$, so $gu$ and $gv$ represent the same grid cell for every $g$. The index sums of
the nine words in $U$ are $-2,\dots,2$ with multiplicities $1,2,3,2,1$, so $|\Pairs|=0+2+6+2+0=10$ ordered pairs. A direct
computation shows that the offsets of the pairs with $\sigma=\pm1$ coincide with offsets of pairs with $\sigma=0$. Hence
$\Offs$ consists of the three elements
$o_1=b^2ab^{-1}a^{-1}b^{-1}$, $o_2=ba^{-1}bab^{-2}$, $o_3=ba^{-1}ba^2b^{-1}a^{-1}b^{-1}$ and their inverses, so
$\nu=|\Offs|=6$ and the palette has $7$ colors.

\begin{definition}[$\Pi_\delta$]
$\Pi_\delta$ is the problem in normal form with input alphabet $I=A\sqcup\{\st\}$, outputs $(y,c)\in A\times[\nu+1]$,
and checking radius $\rho=4$. For an input $x$ and an output $(y,c)$ define, at $g\in\F$,
\[
 \ok(g)\iff \text{the types of }x(gp_{-1}),x(gp_0),x(gp_1)\text{ coincide, and } c(gu)=c(gv)\ \text{for all }(u,v)\in\Pairs .
\]
The constraint at $g$ is:
\begin{enumerate}[label=(T\arabic*),leftmargin=*]
\item if $x(g)\in A$, then $y(g)=x(g)$;
\item if $x(g)=\st$ and not $\ok(g)$, then $y(g)=0$;
\item if $x(g)=\st$ and $\ok(g)$, then $y(g)=\delta\bigl(y(gp_{-1}),y(gp_0),y(gp_1)\bigr)$.
\end{enumerate}
\end{definition}

The map $\delta\mapsto\Pi_\delta$ is computable, and the palette size and checking radius do not depend on~$\delta$.

\begin{theorem}\label{thm:lift}
$\Pi_\delta\in O(1)$ if and only if $\delta$ is nilpotent.
\end{theorem}

\subsection{Lower bound via lifts}

\begin{lemma}[Descent]\label{lem:descent}
Let $R$ be a rule of radius $r$ on $\Tr$ and let $x=z\circ q$ for some $z\colon\Z^2\to I$. Then the output of $R$
at $g$ depends only on $q(g)$. More precisely, it equals $F(z|_{q(g)+B_r})$ for a map $F$ that does not depend on
$z$ or $g$.
\end{lemma}
\begin{proof}
The view of $g$ is $u\mapsto z(q(g)+q(u))$, $u\in B_r$, and $q(B_r)$ is the $\ell_1$-ball of radius $r$.
\end{proof}

\begin{proof}[Proof of Theorem~\ref{thm:lift}, ``only if'']
Let a rule $R$ of radius $r$ solve $\Pi_\delta$ and let $\delta$ be non-nilpotent. For a grid input $z$, apply $R$ to
$z\circ q$ and, by Lemma~\ref{lem:descent}, write the output as $(Y,C)\circ q$. For $(u,v)\in\Pairs$ we have
$q(gu)=q(gv)$, hence $c(gu)=c(gv)$. The color part of $\ok(g)$ therefore always holds, and $\ok(g)$ reduces to
the type condition of (G2). The types of $x(gp_i)$ are the types of $z(q(g)^{(i)})$. Hence (T1)--(T3) at $g$ are
exactly (G1)--(G3) at $q(g)$ for $Y$, and $Y(p)=F(z|_{p+B_r})$ is valid for every $z$. This contradicts
Lemma~\ref{lem:gridlower}.
\end{proof}

\subsection{Upper bound via self-certifying colors}

Assume now that $\Phi^T\equiv0^\Z$ with $T\ge1$, and set $M=2(T+1)$. For an input $x$ on $\Tr$, let $\view_M(g)$ be
the view of radius $M$ at~$g$. The \emph{conflict graph} $\Gamma_x$ has vertex set $\F$ and an edge $\{g,go\}$ for
$o\in\Offs$ whenever $\view_M(g)\neq\view_M(go)$. Its maximum degree is at most $\nu$.

\begin{lemma}[Coloring]\label{lem:color}
There is a rule of finite radius that outputs, on every input $x$, a proper coloring
$c\colon\F\to[\nu+1]$ of $\Gamma_x$. In particular, for all $h\in\F$ and $(u,v)\in\Pairs$,
\begin{equation}\label{eq:certify}
c(hu)=c(hv)\ \Longrightarrow\ \view_M(hu)=\view_M(hv).
\end{equation}
\end{lemma}
\begin{proof}
Order the finite set $V=I^{B_M}$ of views as $v_1,\dots,v_{|V|}$. Initially, color each vertex by its view, viewed as a
color outside $[\nu+1]$. This is a proper coloring of $\Gamma_x$. In stage $j=1,\dots,|V|$, all vertices whose view
is $v_j$ simultaneously recolor themselves with the smallest color in $[\nu+1]$ not used by their neighbors in
$\Gamma_x$. Only palette colors are excluded here: neighbors not yet processed still carry their view as a color outside
the palette and exclude nothing.
\begin{itemize}[leftmargin=*]
\item Vertices of one stage are pairwise non-adjacent, since adjacency requires different views.
\item Each vertex has at most $\nu$ neighbors, so a free color exists.
\item Each stage depends on the colors within distance $\ell_{\mathrm{off}}=\max_{o\in\Offs}|o|=8$, so the whole
procedure has radius at most $M+|V|\,\ell_{\mathrm{off}}$.
\item The procedure is defined through views and hence is equivariant.
\end{itemize}
Implication~\eqref{eq:certify} holds because $(hu,hv)=(hu,hu\cdot u^{-1}v)$ is a potential edge of $\Gamma_x$.
\end{proof}

\begin{figure}[t]
\centering
\begin{tikzpicture}[x=1.15cm,y=1.0cm,every node/.style={font=\footnotesize}]
\node[draw,circle,inner sep=1.5pt] (g) at (4,0) {$g$};
\foreach \i/\x in {-1/1,0/4,1/7} { \node[draw,circle,inner sep=1pt] (c\i) at (\x,-1.2) {}; \draw (g)--(c\i)
  node[midway,fill=white,inner sep=1pt] {$p_{\i}$}; }
\foreach \i/\x in {-1/1,0/4,1/7} { \foreach \j/\d in {-1/-1,0/0,1/1} {
  \node[draw,circle,inner sep=1pt] (d\i\j) at (\x+\d*0.95,-2.4) {}; \draw (c\i)--(d\i\j); } }
\node[below=2pt of d-11] {$u=p_{-1}p_{1}$};
\node[below=2pt of d00] {$v=p_{0}p_{0}$};
\node[below=2pt of d1-1] {$p_{1}p_{-1}$};
\draw[dashed,thick,bend right=25] (d-11) to node[below,yshift=-14pt] {colors compared} (d00);
\node[align=left,anchor=west] at (8.4,-1.2) {all three end in grid\\cell $q(g)+(0,-2)$};
\end{tikzpicture}
\caption{Two layers of the cone of $g$. The three words with index sum $0$ end at different vertices of $\Tr$ but
represent the same grid cell. The check $\ok(g)$ compares the colors of such pairs; by Lemma~\ref{lem:color}, equal
colors certify equal views of depth $M$, which is what the proof of Lemma~\ref{lem:cone} needs.}
\label{fig:cone}
\end{figure}
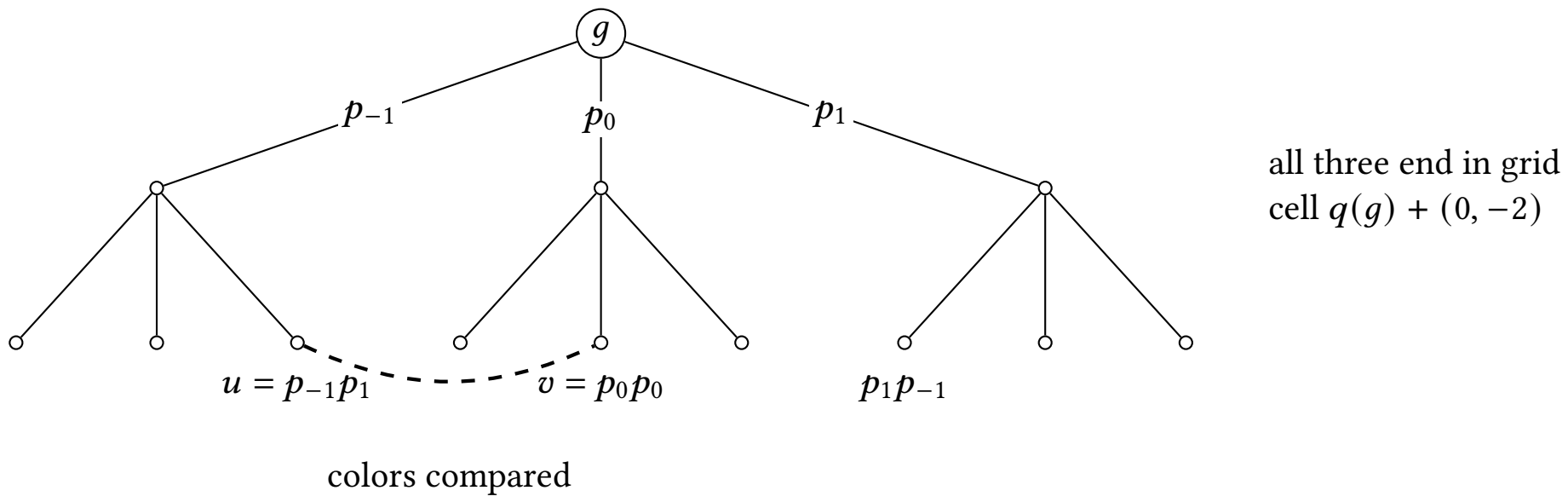

Fix $x$ and the coloring $c$ of Lemma~\ref{lem:color}. Then $\ok(g)$ is determined. Define
$H\colon A^{\F}\to A^{\F}$ by
\[
H(y)(g)=\begin{cases}
x(g) & \text{if }x(g)\in A,\\
0 & \text{if }x(g)=\st\text{ and not }\ok(g),\\
\delta\bigl(y(gp_{-1}),y(gp_0),y(gp_1)\bigr) & \text{otherwise,}
\end{cases}
\]
let $y^0(g)=x(g)$ if $x(g)\in A$ and $y^0(g)=0$ otherwise, and let $y^k=H^k(y^0)$. A pair $(y,c)$ satisfies
(T1)--(T3) everywhere iff $H(y)=y$. The rule ``output $(y^T(g),c(g))$'' has finite radius, since $y^T(g)$ depends
only on the cone $\{gp_{i_1}\cdots p_{i_\ell}:\ell\le T\}$ and on $\ok$ there. It remains to show $H(y^T)=y^T$, i.e.,
$y^{T+1}=y^T$. Call $L_\ell(g)=\{gp_{i_1}\cdots p_{i_\ell}\}$ the \emph{layer} $\ell$ of the cone of~$g$.

\begin{lemma}[Cone lemma]\label{lem:cone}
Let $1\le k\le T+1$, $x(g)=\st$, and $y^k(g)\neq0$. Then there is $d\in\{1,\dots,k\}$ such that:
\begin{enumerate}[label=(\roman*),leftmargin=*]
\item every vertex in the layers $\ell<d$ has input $\st$ and satisfies $\ok$;
\item every vertex in layer $d$ has an input in $A$, and $x(gw)$ for $|w|_p=d$ depends only on $\sigma(w)$; write
$\xi_s$ for this letter, $|s|\le d$, and extend $\xi$ arbitrarily;
\item $y^m(g)=\Phi^d(\xi)_0$ for every $m\ge d$.
\end{enumerate}
Consequently $d<T$.
\end{lemma}

\begin{proof}
For a word $w=p_{i_1}\cdots p_{i_\ell}$ write $|w|_p=\ell$ for the number of factors. We prove by induction on $\ell$ the
following claim $(\mathrm{H}_\ell)$:
\begin{itemize}[leftmargin=*]
\item all vertices of the layers $\ell'<\ell$ have input $\st$ and satisfy $\ok$;
\item $y^{k-\ell'}(gw)\neq0$ for every $w$ with $|w|_p=\ell'\le\ell$.
\end{itemize}
The base $(\mathrm{H}_0)$ is the assumption.

\emph{Path independence.} Assume $(\mathrm{H}_\ell)$ and let $|w|_p=|w'|_p=\ell$ with $\sigma(w)=\sigma(w')$.
\begin{enumerate}[label=(\alph*),leftmargin=*]
\item \emph{The two index sequences are connected by elementary moves.} An elementary move replaces two adjacent
indices $(i,j)$ by $(i',j')$ with $i+j=i'+j'$ and $i',j'\in\{-1,0,1\}$. Repeatedly moving a unit to the left, that is, replacing $(i,j)$ by $(i+1,j-1)$ when $i<1$ and $j>-1$ (including
$(0,0)\mapsto(1,-1)$), reaches the lexicographically largest sequence with the given sum, so the set of sequences with a fixed sum is
connected under elementary moves.
\item \emph{One move at positions $\kappa+1,\kappa+2$ does not change the input at the end.} Write the two words as
$w_0uw_1$ and $w_0vw_1$ with $|w_0|_p=\kappa\le\ell-2$ and $(u,v)\in\Pairs$. By $(\mathrm{H}_\ell)$, $\ok(gw_0)$
holds, so $c(gw_0u)=c(gw_0v)$, and by~\eqref{eq:certify} $\view_M(gw_0u)=\view_M(gw_0v)$. The suffix $w_1$ has
length at most $2(\ell-\kappa-2)\le2(k-2)\le2(T-1)<2(T+1)=M$, since $\kappa\ge0$ and $\ell\le k\le T+1$. Hence $x(gw_0uw_1)=x(gw_0vw_1)$.
\end{enumerate}
Chaining moves gives $x(gw)=x(gw')$.

\emph{Uniform type.} Every vertex $h$ of layer $\ell-1$ satisfies $\ok(h)$, so its three children $hp_{-1},hp_0,hp_1$
have the same type. The children of a vertex with index sum $s$ have sums $s-1,s,s+1$; by path independence the type
is a function of the sum. Consecutive sums share children, so the whole layer $\ell$ has a single type.

\emph{Inductive step.} If layer $\ell$ has type $A$, set $d=\ell$; note $d\ge1$ because $x(g)=\st$. Otherwise layer
$\ell$ consists of stars. Then $\ell<k$, since $y^{k-\ell}(gw)\neq0$ and $y^0$ vanishes on stars. For $|w|_p=\ell$,
the value $y^{k-\ell}(gw)$ is a nonzero result of $H$ at a star. By the definition of $H$ (the second case outputs
$0$), this forces $\ok(gw)$. By the spreading property it also forces
$y^{k-\ell-1}(gwp_i)\neq0$ for all $i$. This is $(\mathrm{H}_{\ell+1})$. Since every layer up to $k$ is reached,
some $d\le k$ exists.

\emph{Value.} Let $m\ge d$. Vertices of layer $d$ keep their input under $H$. For layers $\ell<d$, the case of $H$ is
fixed by $x$ and $\ok$, which are fixed. By downward induction on $\ell$ and path independence,
$y^{m-\ell}(gw)=\Phi^{d-\ell}(\xi)_{\sigma(w)}$ for $|w|_p=\ell<d$. Hence $y^m(g)=\Phi^d(\xi)_0$, which is (iii).
Since $y^k(g)\neq0$ and $\Phi^d\equiv0^\Z$ for $d\ge T$, we get $d<T$.
\end{proof}

\begin{proof}[Proof of Theorem~\ref{thm:lift}, ``if'']
We show $y^{T+1}(g)=y^T(g)$ for every $g$.
\begin{itemize}[leftmargin=*]
\item If $x(g)\in A$, both values equal $x(g)$.
\item If $x(g)=\st$ and $y^T(g)\neq0$, Lemma~\ref{lem:cone} with $k=T$ gives $d<T$ and $y^{T+1}(g)=y^T(g)$.
\item If $y^{T+1}(g)\neq0$, Lemma~\ref{lem:cone} with $k=T+1$ again gives $y^T(g)=y^{T+1}(g)$.
\item Otherwise both values vanish.
\end{itemize}
Hence $H(y^T)=y^T$, and the rule $g\mapsto(y^T(g),c(g))$ solves $\Pi_\delta$.
\end{proof}

\begin{proposition}[the colors are necessary]\label{prop:colors}
Let $\delta(1,1,1)=2$, $\delta(2,1,2)=1$, and $\delta=0$ otherwise. Then $\Phi^2\equiv0$, so $\delta$ is nilpotent, but the
variant of $\Pi_\delta$ without colors (that is, with $\ok(g)$ reduced to the type condition) has no rule of finite radius.
\end{proposition}
(The proof is in Appendix~\ref{app:deferred}.)
The construction in the proof, together with randomized tests on lifted inputs with planted defects, was also checked by
computer; the code will be provided as ancillary files of the arXiv version.

\section{From the Cayley tree to finite trees}\label{sec:trees}

We now encode $\Pi_\delta$ as an LCL $\Lam_\delta$ on finite trees of maximum degree~$4$.

\paragraph{The LCL $\Lam_\delta$.}
Inputs are a label $x(v)\in I$ on every node and a direction label in $\Sym$ on every half-edge. An edge $\{u,v\}$ is
\emph{active} if it carries $s$ at $u$ and $s^{-1}$ at $v$, and $s$ (resp.\ $s^{-1}$) occurs exactly once among the
half-edge labels at $u$ (resp.\ $v$). The connected components of active edges are \emph{active components}. The active edges at a node carry pairwise distinct labels. Hence reading the labels along a path that
does not backtrack yields a reduced word, and each active component embeds into $\Tr$, uniquely up to left translation. Outputs are pairs $(y,c)$ on nodes; in the half-edge formalism of~\cite[Definition 2.2]{GrunauRozhonBrandt22},
all half-edges of a node carry the same output, which is read as the node's output. The constraint at $v$ applies only if
the image of $v$ has its whole $\rho$-ball $B_\rho$ inside the image of its active component; then it is the
constraint of $\Pi_\delta$ at the image of $v$. Otherwise there is no constraint. The checking radius is a constant,
and $\delta\mapsto\Lam_\delta$ is computable.

\begin{lemma}\label{lem:rule2local}
If $\Pi_\delta$ is solved by a rule of radius $r$, then $\Lam_\delta$ has an $O(1)$-round algorithm.
\end{lemma}
\begin{proof}
Each node $v$ collects its $(r+\rho+1)$-neighborhood and computes the image of its active component near $v$. It then
completes this image to an input on all of $\Tr$ by assigning $\st$ to every vertex outside the image, and outputs the
rule's value at its own image. This value depends only on the completed input within distance $r$. That part is determined
by the collected neighborhood: the image of an active component is a subtree of $\Tr$, hence geodesically convex, so a
vertex of $\Tr$ within distance $r$ of the image of $v$ either belongs to the image of
the component, and is then seen by $v$, or receives $\st$. The completion is canonical. All nodes of one component therefore evaluate the rule on
the same input on $\Tr$, up to translation, which the rule respects. Every applicable constraint of $\Lam_\delta$ is
then a constraint of $\Pi_\delta$ on that input.
\end{proof}

\begin{lemma}\label{lem:local2rule}
If $\Lam_\delta$ has a deterministic LOCAL algorithm with a constant number $t$ of rounds on all trees of maximum
degree~$4$, then $\Pi_\delta$ is solved by a rule of finite radius.
\end{lemma}

\begin{proof}
We remove the identifiers by a Ramsey argument in the style of Naor and Stockmeyer~\cite[Lemma 3.2]{NaorStockmeyer95},
using an ordering of $\F$ that is compatible with translations.

\emph{An invariant order.} Free groups are left-orderable~\cite{ClayRolfsen16}. Fix a total order $\prec$ on $\F$ with
$u\prec v\Rightarrow wu\prec wv$. Use the canonical port numbering that sorts the half-edges at each node by their
direction labels.

\emph{Fixing the size and the identifiers.} Let $k=|B_t|$ and $W=B_{t+\rho}$. For a $k$-element set
$S\subseteq[N_0]$, let $\chi(S)$ be the function that maps every input pattern $\pi\in I^{B_t}$ to the output of the
algorithm, run with size parameter $N_0$, at the center of a $t$-neighborhood with inputs $\pi$ in which all nodes have
degree~$4$, all edges are active, ports are canonical, and the identifiers are the elements of $S$ assigned in
$\prec$-order. The number of possible values of $\chi$ does not depend on $N_0$. By
Ramsey's theorem~\cite{GrahamRothschildSpencer90}, for $N_0$ large enough there is $J\subseteq[N_0]$ with
$|J|\ge|W|$ on which $\chi$ is constant on $k$-subsets; call its value $R$. We may also assume
$N_0>|B_{t+\rho+1}|$.

\emph{Correctness.} Let $x$ be an input on $\Tr$ and $g\in\F$. Build a finite tree: the ball $gB_{t+\rho+1}$ with
inputs $x$ and all edges active, plus a path attached to one leaf that brings the size to exactly $N_0$. The leaf then has
degree~$2$, so the maximum degree stays~$4$; concretely, if the leaf's existing edge carries $s$ at the leaf, the new edge carries some $t\neq s$ on both of its
half-edges and every further path edge carries $a$ on both half-edges; since no element of $\Sym$ is its own inverse,
no label is repeated at the leaf and all path edges are inactive. We use
the view convention of~\cite[Definition 2.1]{GrunauRozhonBrandt22}: a $t$-round node sees the half-edges, and their
labels, of all nodes within distance~$t$. Give the
vertices of $gW$ the identifiers from $J$ in $\prec$-order of their positions $g^{-1}(\cdot)\in W$, and give the other
vertices unused identifiers from $[N_0]$. These identifiers lie in the polynomial range required by the LOCAL model.
\begin{itemize}[leftmargin=*]
\item For $h\in gB_\rho$, the $t$-neighborhood of $h$ lies in $gW$. It does not see the attached path, which starts
at distance $t+\rho+1$ from $g$.
\item The identifiers on $hB_t$ form a $\prec$-increasing assignment from a $k$-subset of $J$. This uses
left-invariance: the order of $hu,hu'$ is the order of $u,u'$.
\item Hence the algorithm outputs $R(\text{view of }h)$ at every $h\in gB_\rho$.
\end{itemize}
The algorithm is correct on this tree, and the constraint of $\Lam_\delta$ at $g$ applies and equals the constraint of
$\Pi_\delta$. So $R$ satisfies the constraint at $g$. As $x$ and $g$ were arbitrary, $R$ solves $\Pi_\delta$.
\end{proof}

\begin{theorem}\label{thm:inputs}
It is undecidable whether an LCL with input labels can be solved in $O(1)$ rounds by a deterministic LOCAL algorithm on
all trees of maximum degree~$4$.
\end{theorem}

\begin{proof}
By Lemmas~\ref{lem:rule2local} and~\ref{lem:local2rule}, $\Lam_\delta$ has complexity $O(1)$ iff $\Pi_\delta\in O(1)$.
By Theorem~\ref{thm:lift}, this holds iff $\delta$ is nilpotent. The map $\delta\mapsto\Lam_\delta$ is computable, so
Theorem~\ref{thm:kari} gives undecidability.
\end{proof}

\begin{remark}\label{rem:scope}
Several remarks on the scope of Theorem~\ref{thm:inputs}.
\begin{enumerate}[leftmargin=*]
\item \emph{Solutions always exist.} For every $\delta$, $\Lam_\delta$ is solvable on every finite tree: take constant
colors and fill in $y$ in increasing order of the $b$-height. So what is undecidable is the complexity, not the
existence of a solution. By~\cite[Theorem 3.11]{GrunauRozhonBrandt22}, every LCL on trees with deterministic or randomized
complexity $o(\log^*n)$ has deterministic complexity $O(1)$. Hence $\Lam_\delta$ has complexity $O(1)$ if $\delta$ is nilpotent and
$\Omega(\log^*n)$ otherwise, and distinguishing these two cases is undecidable.
\item \emph{Larger degree.} Lemma~\ref{lem:rule2local} holds on trees of any maximum degree: extra half-edges repeat a
label and are inactive. Lemma~\ref{lem:local2rule} only uses trees of maximum degree~$4$. Hence the theorem holds for
trees of maximum degree~$\Delta_0$ for every fixed $\Delta_0\ge4$.
\item \emph{Randomized algorithms.} By~\cite[Theorem 3.11]{GrunauRozhonBrandt22}, an LCL on trees that has a
randomized constant-time algorithm also has a deterministic one. Hence Theorems~\ref{thm:inputs} and~\ref{thm:main} also
hold for randomized algorithms.
\item \emph{No computable radius bound.} There is no computable function $B$ such that $\Lam_\delta$ is solvable in
$B(|\delta|)$ rounds whenever it has complexity $O(1)$. Otherwise, by Lemma~\ref{lem:local2rule}, $\Pi_\delta$ would have a
rule of radius at most $B(|\delta|)+1$ whenever it has any rule, and the existence of a rule of a given radius is a finite
check over input patterns. This would decide nilpotency.
\item \emph{All degrees, with or without inputs.} By Lemma~\ref{lem:rule2local} and its analogue in
Section~\ref{sec:noinput}, the results hold for every fixed maximum degree $\Delta_0\ge4$ (with inputs) and
$\Delta_0\ge3$ (without inputs). An input-free LCL is a special case of an LCL with inputs, so the case of maximum
degree~$3$ with inputs follows as well.
\end{enumerate}
\end{remark}

\begin{corollary}\label{cor:sft}
It is undecidable whether the projection onto the full shift of a given subshift of finite type over $\F$ (resp.\ over
$\Z^2$) admits a continuous shift-equivariant section.
\end{corollary}

For $\F$, this is Theorem~\ref{thm:lift} restated through the Curtis--Hedlund--Lyndon theorem. For $\Z^2$, it follows
from Lemma~\ref{lem:gridlower} together with the proof of Lemma~\ref{lem:cone} on the grid, where colors are not needed
because paths with equal index sums end in the same cell. The $\Z^2$ case may well be known in symbolic dynamics; we
include it for completeness. For contrast, emptiness of subshifts of finite type over free groups is
decidable~\cite{Piantadosi08}.

\section{Undecidability without inputs at maximum degree three}\label{sec:noinput}

In this section we prove Theorem~\ref{thm:main}.

We encode the inputs of $\Pi_\delta$ by the shape of the tree. Attaching trees to encode inputs
was used by Balliu et al.~\cite[Section~3.8]{BalliuEtAl19paths}. Our construction also encodes
four distinct directions at a vertex using only degree~$3$.

\subsection{The structural encoding}

\begin{figure}[t]
\centering
\begin{tikzpicture}[x=1cm,y=0.85cm,every node/.style={font=\footnotesize},
  v/.style={draw,circle,inner sep=1.2pt}, len/.style={fill=white,inner sep=1pt}]
\node[v,label=above:$C$] (C) at (0,0) {};
\node[v,label=above:$L$] (L) at (-2.2,0) {};
\node[v,label=above:$R$] (R) at (2.2,0) {};
\draw (C)--(L) node[midway,len] {1};
\draw (C)--(R) node[midway,len] {2};
\draw (C)--(0,-1.3) node[midway,len] {$j(x)$} node[below] {leaf};
\foreach \n/\x/\l/\lab in {Pa/-3.4/3/{P_a},Pai/-1.0/4/{P_{a^{-1}}},Pb/1.0/5/{P_b},Pbi/3.4/6/{P_{b^{-1}}}} {
  \node[v,label={[yshift=-1pt]below left:$\lab$}] (\n) at (\x,-2.2) {}; }
\draw (L)--(Pa) node[midway,len] {3}; \draw (L)--(Pai) node[midway,len] {4};
\draw (R)--(Pb) node[midway,len] {5}; \draw (R)--(Pbi) node[midway,len] {6};
\foreach \n in {Pa,Pai,Pb,Pbi} { \draw (\n)--++(-0.35,-0.6) node[below] {\scriptsize leaf};
  \draw[thick] (\n)--++(0.35,-0.9) node[below] {\scriptsize 7}; }
\end{tikzpicture}
\caption{A block. Numbers are path lengths; internal path vertices have degree~$2$. The center $C$ encodes the input
$x$ by the length $j(x)$ of its leaf arm; the sockets $P_s$ are joined to the opposite sockets of neighboring blocks by
paths of length~$7$ (thick), or end in a dead-end path of length~$7$.}
\label{fig:block}
\end{figure}
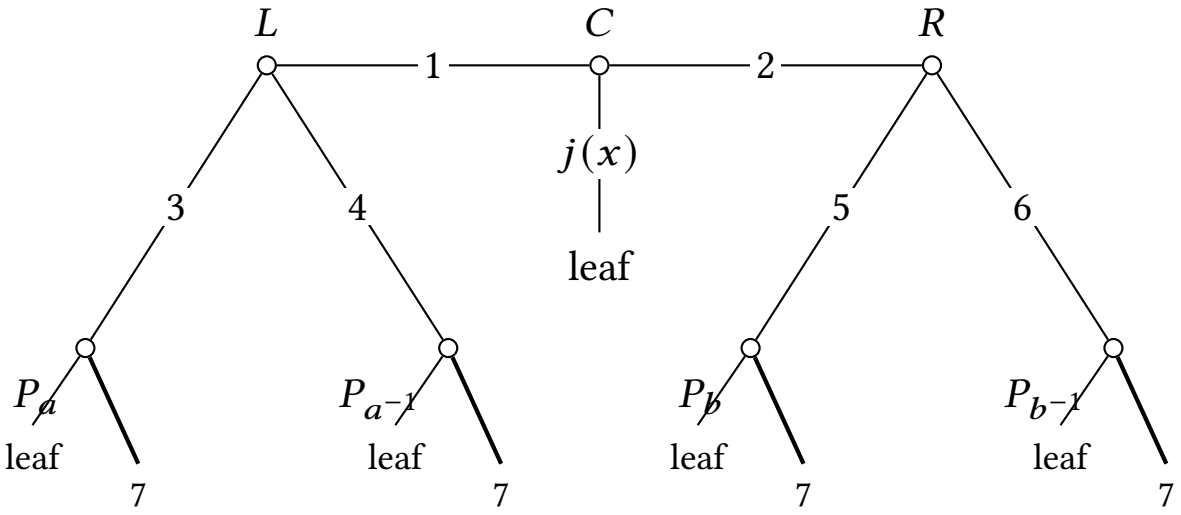

For any degree-three vertex, a choice of incident edge determines an \emph{arm}. Follow that
edge and continue through degree-two vertices until reaching a vertex of a different degree.
Write $(\ell,d)$ for an arm with length $\ell$ and endpoint degree $d$. Fix a bijection
$j\colon I\to\{1,\ldots,|I|\}$.

A block has a center $C$, junctions $L,R$, and four sockets $P_s$ for $s\in S$. All these vertices
have degree~$3$. The arm descriptions in the table distinguish their roles.
\begin{center}
\begin{tabular}{ccl}
\hline
Vertex & Arm signatures & Connections within the block \\
\hline
$C$ & $(j(x),1), (1,3), (2,3)$ & The branch endpoints are $L,R$, respectively. \\
$L$ & $(1,3), (3,3), (4,3)$ & Lengths $3,4$ lead to $P_a,P_{a^{-1}}$. \\
$R$ & $(2,3), (5,3), (6,3)$ & Lengths $5,6$ lead to $P_b,P_{b^{-1}}$. \\
$P_s$ & $(1,1), (\ell_s,3)$, long arm & Length $\ell_s$ leads back to its junction. \\
\hline
\end{tabular}
\end{center}
Here $(\ell_a,\ell_{a^{-1}},\ell_b,\ell_{b^{-1}})=(3,4,5,6)$, and the first six vertices after
$P_s$ on its long arm have degree~$2$. The block consists of $C,L,R,P_s$, their connecting
paths, the input path of length $j(x)$, and the four socket leaves. The long arms lie outside
the block.

To encode a directed-edge-labeled subtree of $\Tr$ with inputs in $I$, replace every vertex by
its block. For each Cayley edge, connect the two corresponding inverse sockets by a path of
length~$7$. Complete each unused socket with a path of length~$7$ ending in a leaf. This yields
a tree of maximum degree~$3$, including when the encoded subtree is a singleton. The same
construction encodes the whole infinite tree.

On an arbitrary finite tree of maximum degree~$3$, a physical vertex is a \emph{real center}
if its neighborhood satisfies the whole block description, with some $x\in I$. The arm lengths
and endpoint degrees determine the roles uniquely. A center has two short arms to degree-three
vertices, of lengths $1$ and $2$, and a leaf arm. A junction has three short arms to degree-three
vertices, with distinct lengths. A socket has a leaf neighbor, one short arm to a degree-three
vertex of length $\ell_s$, and one arm whose first six vertices have degree~$2$. Thus the
roles are disjoint, including across different blocks. Each junction has only one possible
center and each socket only one possible junction, so the recognized blocks share no branch
vertices. They also share no internal vertices or leaves, as any degree-two interior vertex or
leaf determines the corresponding arm up to reversal. Vertices of degree below
three cannot act as centers. On clean encodings, exactly the intended centers are real.

For each real center, read its input $x$ from its leaf arm. Its direction $s$ is active if
the long arm of $P_s$ is a path of length exactly~$7$ to the opposite socket $P_{s^{-1}}$ of a
real center, and is also the long arm there. The decoded graph has the real centers as vertices
and these paths as edges, with reciprocal directions. All other connections are inactive.
The active paths are internally disjoint and meet the blocks only at their endpoints. Contracting
the blocks and replacing the active paths by single edges gives a forest, since a cycle, loop or
parallel edge in the decoded graph would give a cycle in the physical tree. Distinct outgoing
directions and reciprocity imply that a nonbacktracking walk reads a reduced word. Each decoded
component therefore embeds in $\Tr$, uniquely up to left translation, as a geodesically convex
subtree.

The distances from $C$ to the sockets are $(4,5,7,8)$. The block test examines six further
vertices along each long arm and uses one additional layer to read all inspected degrees.
Together with the input path of length at most~$|I|$, this gives a radius of $D_{\mathrm{dec}}=\max(|I|,14)+1$.
The distance between two active centers is at most~$22$,
the maximum over inverse pairs of the two center-to-socket distances plus~$7$. From any center
we search for candidate neighbor centers within distance~$22$; recognizing them and testing the connections
between their sockets requires a ball of radius $22+D_{\mathrm{dec}}$.
All paths needed for the test lie in the collected ball, since balls in a tree are convex.
By exploring one decoded step at a time, the induced decoded ball of radius $k$ and its inputs
are determined by physical radius $22k+D_{\mathrm{dec}}$.

\paragraph{The LCL $\Lam_\delta^*$.}
Every physical vertex outputs a symbol in $O=A\times[7]$ (formally on all its half-edges, which must agree). At a real center whose decoded component
contains its entire Cayley ball of radius $\rho$, impose the constraint of $\Pi_\delta$ on that
ball. Every other vertex is not constrained by $\Pi_\delta$. This includes a real center at which any required
direction walk fails. The checker uses only the undirected topology and vertex outputs, and its
radius is at most $22\rho+D_{\mathrm{dec}}$. Its finite table can be enumerated effectively.

\subsection{Equivalence of constant-time solvability}

\begin{lemma}\label{lem:noinput-rule2local}
A radius-$r$ rule for $\Pi_\delta$ yields a $(22r+D_{\mathrm{dec}})$-round algorithm for $\Lam_\delta^*$.
\end{lemma}

\begin{proof}
A real center collects its decoded ball of radius $r$, places itself at the identity of $\F$,
and applies the rule after assigning $\st$ to the missing positions of $B_r$. All other vertices
output a fixed symbol. To see correctness, embed a whole decoded component in $\Tr$ and extend
its input by $\st$. Convexity ensures that each locally completed view is the restriction
of this same input around its center, expressed in that center's coordinates. The rule is
equivariant under left translations. Every enabled check now agrees with the corresponding
check of $\Pi_\delta$ on the completed input.
\end{proof}

\begin{lemma}\label{lem:noinput-local2rule}
A deterministic constant-round algorithm for $\Lam_\delta^*$ on all finite trees of maximum
degree~$3$ yields a finite-radius rule for $\Pi_\delta$.
\end{lemma}

\begin{proof}
Let $\mathcal A$ solve $\Lam_\delta^*$ in $t$ rounds, and set $r=t+1$. As in
Lemma~\ref{lem:local2rule}, we use finite Ramsey theory and a left-invariant order on $\F$
\cite{NaorStockmeyer95,GrahamRothschildSpencer90,ClayRolfsen16}.

In the infinite encoding, give each physical vertex a coordinate $(g,\alpha)$. For a block
vertex, $g$ is its center. For an interior vertex of a connecting path, $g$ is the endpoint
whose direction is $a$ or $b$; for a vertex of a dead-end path (an unused socket, including the padding path below),
$g$ is the center of the unique block at its end. The coordinate $\alpha$ specifies the position within the block
or the index along the corresponding path from its positive end. Fix an order on these finitely
many positions, using positions $1,\ldots,|I|$ for the input path and keeping exactly its first
$j(x(g))$ positions. Order the coordinates lexicographically using the left-invariant order
on $\F$. Number ports locally in the order of the neighbor coordinates. Left translations,
with the input translated along with the tree, preserve this ordering and port numbering.

Across a physical edge, the owners $g$ coincide or are adjacent in $\Tr$. Each $t$-view of
a real center, including its boundary incidences, is therefore determined before assigning
identifiers by the input at owners in its translated $B_r$. For each pattern
$\pi\in I^{B_r}$, write $k(\pi)$ for the number of vertices in its physical $t$-view. Fix
a uniform bound $K$ on $k(\pi)$ and let $h_0=K|B_\rho|$.

For any input $x$ encode the finite subtree $B_{r+\rho+1}$ with the restriction of $x$.
For each $h\in B_\rho$, the view of $C_h$ through radius $t$ and its boundary incidences
coincide with those of the infinite encoding when given the same ports. Their owners in the
infinite encoding lie in $B_{r+\rho}$. The finite tree can be padded to any larger size by
attaching a path to the leaf of one unused socket at a boundary block. The changed leaf and the
new vertices are outside the relevant views. The socket retains its first six degree-two
vertices and never becomes active along the extended arm. The added path creates no new
degree-three vertices and leaves the decoded forest intact. The size of the tree before
padding has a uniform upper bound over all inputs.

Choose the size parameter $N_0$ larger than this bound. For each $1\le k\le K$, color the
$k$-subsets $J'\subseteq[N_0]$ by the vector of outputs of $\mathcal A$ on all canonical
views with $k(\pi)=k$, with size parameter $N_0$ and identifiers from $J'$ assigned in
coordinate order. These views are realizable by the preceding padding construction. The
number of colors for each $k$ is bounded independently of $N_0$. For sufficiently large
$N_0$, the finite Ramsey theorem applied successively to the $K$ colorings yields a set
$J\subseteq[N_0]$ of size at least $h_0$ homogeneous for each coloring. Define $R(\pi)$ to be
the output on the canonical view for $\pi$ for any $k(\pi)$-subset of $J$.

For an arbitrary $x$, take the finite instance padded to size $N_0$, with the port numbering inherited from the infinite encoding. Assign identifiers from $J$
in coordinate order to the union of the $t$-views of $C_h$ for $h\in B_\rho$. Use the remaining
identifiers from $[N_0]$ elsewhere. By left invariance, the induced order on the view of $C_h$
agrees with the canonical order in coordinates translated by $h^{-1}$. Thus $\mathcal A$ gives
$R$ of the corresponding input pattern at each $C_h$. In the finite instance, the check at
$C_1$ is enabled and is precisely the check of $\Pi_\delta$ at the identity. Correctness of
$\mathcal A$ proves that $R$ passes this check for arbitrary $x$. Equivariance gives the same
conclusion at every vertex of $\Tr$.
\end{proof}

\begin{proof}[Proof of Theorem~\ref{thm:main}]
By Lemmas~\ref{lem:noinput-rule2local} and~\ref{lem:noinput-local2rule}, $\Lam_\delta^*$ has
complexity $O(1)$ exactly when $\Pi_\delta$ has a rule of finite radius. By
Theorem~\ref{thm:lift}, this holds exactly when $\delta$ is nilpotent. The construction is
effective, so Theorem~\ref{thm:kari} gives undecidability.

Every $\Lam_\delta^*$ instance has a legal output. Use a constant color and process the
centers of each decoded component in increasing order of their $b$-coordinate under
abelianization. Assign $y$ as required by the check, or arbitrarily at an unconstrained
center. Each predecessor of a constrained star has a strictly smaller $b$-coordinate,
so its value is available whenever the transition constraint applies.

Minimality of the degree bound: trees of maximum degree~$2$ are paths. For LCLs without inputs on paths, the complexity
class on the path lengths where a solution exists is decidable~\cite{BalliuEtAl19paths,ChangStudenySuomela20};
see~\cite[Section~1.4]{GrunauRozhonBrandt22}. Whether a solution exists for every path length is decided by checking
universality of a unary finite automaton that guesses the outputs and verifies windows of bounded length, including the
two ends; the single-vertex path is checked directly.
\end{proof}

\subsection{An exact dichotomy}

\begin{theorem}\label{thm:dichotomy}
For every cellular automaton $\delta$ with a spreading state, the LCLs $\Lam_\delta$ (on trees of maximum degree~$4$) and
$\Lam_\delta^*$ (on trees of maximum degree~$3$) have deterministic complexity $O(1)$ if $\delta$ is nilpotent and
$\Theta(\log^*n)$ otherwise. In particular, it is undecidable whether an input-free LCL on trees of maximum degree~$3$ has
complexity $O(1)$ or $\Theta(\log^*n)$, even under the promise that one of the two holds.
\end{theorem}

(The proof is in Appendix~\ref{app:deferred}.)

\section{Byzantine tasks}\label{sec:byz}

\paragraph{Model.}
There are $n$ processes connected by a complete network of point-to-point channels. Computation proceeds in
synchronous rounds, the receiver knows the sender of each message, and there are no signatures. Processes are
named $1,\dots,n$, know $n$, and messages have unbounded size. At most $f$ processes are Byzantine; the set of faulty
processes is fixed in advance but unknown, and faulty processes may know everything, including all inputs.
Protocols are deterministic and every process outputs after a fixed number $r$ of rounds. A \emph{finite task} $(I,O,\Delta)$ consists of finite sets $I$ and
$O$ and, for every $C\subseteq[n]$ with $|C|\ge n-f$, a relation $\Delta_C\subseteq I^C\times O^C$. A protocol solves
the task in $r$ rounds if in every execution with correct set $C$, the inputs $x_C$ and the outputs $o_C$ after $r$
rounds satisfy $\Delta_C(x_C,o_C)$. Faulty processes may behave arbitrarily, including exactly like correct ones;
$\Delta_C$ refers to the actual set $C$ of correct processes. Write $\Byz(r)$ for the existence of such a protocol. The task is
\emph{solvable} if $\Byz(r)$ holds for some~$r$.

\paragraph{Covering rules.}
A covering of $K_n$ is a graph $\mathcal{H}$ with a labeling $\lambda\colon V(\mathcal{H})\to[n]$ such that the
neighbors of every vertex $v$ carry pairwise distinct labels, namely each label in $[n]\setminus\{\lambda(v)\}$ exactly
once. The universal cover $\Tr_n$ is the $(n-1)$-regular tree. The
\emph{view of radius $r$} of a vertex $v$ of a labeled covering consists of $\lambda(v)$ and the inputs read at the
ends of all non-backtracking label walks of length $\le r$ from~$v$. A \emph{cover rule} of radius $r$ maps views to
outputs. It \emph{solves} the task if for every covering $\mathcal{H}$ with inputs and every clique $K$ of
$\mathcal{H}$ with $|K|\ge n-f$, $\Delta_{\lambda(K)}$ holds for the inputs and outputs on~$K$. Write $\CA_n(r)$ for
the existence of such a rule.

\begin{theorem}\label{thm:cover}
For all $n,f,r$ and every finite task, $\Byz(r)\iff\CA_n(r)$.
\end{theorem}

Topological characterizations of solvability are known for asynchronous Byzantine systems~\cite{MendesTassonHerlihy14},
and tight round bounds for $k$-set agreement in synchronous Byzantine systems~\cite{MendesHerlihy17}; we are not aware of
an exact round-preserving characterization of synchronous Byzantine solvability for arbitrary finite tasks. Its two
ingredients are classical: views on universal covers are the standard tool for anonymous
networks~\cite{Angluin80,YamashitaKameda96}, and the full-information forwarding used below is a form of exponential
information gathering~\cite{BarNoyEtAl92,Lynch96}.

The direction $\Rightarrow$ runs copies of the protocol on the covering. For a clique $K$, the processes with
labels outside $\lambda(K)$ are Byzantine and impersonate, towards each correct receiver separately, the corresponding
neighbor in the covering. This is a round-by-round simulation in the spirit of~\cite{FLM86}.

The direction $\Leftarrow$ uses a full-information forwarding protocol along non-backtracking walks. For a fixed
execution with correct set $C$, all correct views are realized simultaneously in a single covering: a clique on $C$
with private infinite trees attached for the faulty labels. Faulty processes may tell different correct processes
different stories. No consistency is needed, because every claim of a faulty process becomes the input of a separate
vertex of a private tree. The full proof is in Appendix~\ref{app:cover}.

For Theorem~\ref{thm:byz} only the consequence ``solvable $\iff$ $\CA_n(r)$ for some $r$'' is needed. Round preservation
is used for Proposition~\ref{prop:fixed}.

\begin{proof}[Proof of Theorem~\ref{thm:byz} for $(n,f)=(5,3)$]
Label the vertices of the Cayley tree $\Tr$ of $\F$ by $\varphi(g)=(\alpha+2\beta)\bmod5$, where $(\alpha,\beta)=q(g)$.
The four neighbors of $g$ have labels $\varphi(g)\pm1$ and $\varphi(g)\pm2$, which are distinct and different from
$\varphi(g)$. Hence $(\Tr,\varphi)$ is the universal cover $\Tr_5$ of $K_5$, and the direction of each edge is determined
by the difference of the labels of its endpoints.

Given $\delta$, define a task for $n=5$, $f=3$ as follows. Since $n-f=2$, cliques have size at least $2$; for
$|C|\ge3$ set $\Delta_C$ to be true. For pairs we use the following compilation, stated for any problem
$\Pi=(I,O,\rho,\mathcal{C})$ in normal form on $\Tr_5=\Tr$.

\begin{lemma}[Table compilation]\label{lem:compile}
Let the outputs be tables $T\colon B_\rho\to I\times O$. For an edge $\{g,gs\}$, $s\in\Sym$, let $E_s$ require:
(i) the input part of $T_g(1)$ equals $x(g)$ and the input part of $T_{gs}(1)$ equals $x(gs)$;
(ii) $T_g(sw)=T_{gs}(w)$ for all $w\in B_\rho$ with $sw\in B_\rho$, and $T_{gs}(s^{-1}w)=T_g(w)$ symmetrically;
(iii) the patterns $T_g$ and $T_{gs}$ belong to $\mathcal{C}$. Then a labeling satisfies $E_s$ on all edges iff
$T_g(w)=(x(gw),y(gw))$ for all $g,w$, where $y(h)$ is the output part of $T_h(1)$, and $y$ solves $\Pi$. Hence
$\Pi\in O(1)$ iff the compiled problem has a rule of finite radius, also when rules may depend on a vertex labeling of $\Tr$.
\end{lemma}
(The proof is in Appendix~\ref{app:deferred}.)

For a pair $C=\{p,p'\}$ of labels, $\Delta_C$ is the relation $E_s$ for the direction $s$ determined by $p'-p$, applied to
the compilation of $\Pi_\delta$. Every edge of every
covering of $K_5$ lifts to an edge of $\Tr_5$ with the same views, and $\Tr_5$ is itself a covering (our definition
allows infinite coverings). Hence $\CA_5(r)$ for some $r$ is equivalent to the existence of a finite-radius rule on
$\Tr_5$ that may also depend on the label $\varphi$.
\begin{itemize}[leftmargin=*]
\item \emph{If $\delta$ is nilpotent,} the rule of Theorem~\ref{thm:lift} (made truthful) works.
\item \emph{If $\delta$ is not nilpotent,} apply a label-dependent rule to a lift $z\circ q$. Since $\varphi$ factors
through $q$, both the label and the view of $g$ depend only on $q(g)$, and Lemma~\ref{lem:descent} applies verbatim.
The resulting grid rule may depend on the position modulo the lattice $\{(\alpha,\beta):\alpha+2\beta\equiv0\}$, which
Lemma~\ref{lem:gridlower} allows. This gives a contradiction as in Section~\ref{sec:lift}.
\end{itemize}
By Theorem~\ref{thm:cover}, the task is solvable iff $\delta$ is nilpotent.
\end{proof}

\begin{lemma}[Grouping]\label{lem:group}
Let a task $\tau$ for $(n_0,f_0)$ be given, and let $[n]$ be partitioned into $n_0$ nonempty groups such that any $f_0$
groups together have at most $f$ members. Then one can compute a task $\tau'$ for $(n,f)$ that is solvable, with the
same number of rounds, iff $\tau$ is.
\end{lemma}

The idea is that each original process is simulated by a group with a fixed representative, and $\Delta'$ is trivial
on correct sets that are not unions of groups. The proof is in Appendix~\ref{app:group}. Partitioning $n\ge5$ into five
groups of sizes $\lfloor n/5\rfloor$ or $\lceil n/5\rceil$, the two smallest groups have exactly $\beta(n)$ members,
so any three groups have at most $n-\beta(n)$ members. This yields Theorem~\ref{thm:byz} for $f\ge n-\beta(n)$. For
$f=n-1$ the task $\tau'$ puts no constraint on a single correct process, but a protocol must still be correct in every
execution with exactly two correct processes forming two groups, where the pair constraints apply.

\begin{corollary}\label{cor:rounds}
For $n=5$, $f=3$, there is no computable function $B$ such that every solvable finite task with description size $m$ is
solvable in at most $B(m)$ rounds. Otherwise Proposition~\ref{prop:fixed}, applied for $r\le B(m)$, would decide
solvability. In particular, an automatic protocol designer that searches over the number of rounds cannot know in
advance how long to search.
\end{corollary}

\begin{remark}[not claimed as a theorem]\label{rem:half}
For $f=n-2$, $n\ge4$, the pair fragment of $\CA_n$ is equivalent to constant-time solvability of LCLs with inputs on
trees. This uses an embedding of arbitrary bounded-degree trees into $\Tr_n$ by ``combs'' whose connecting words lie in
the kernel of the coloring, so that the colors carry no symmetry-breaking information. Combined with
Theorem~\ref{thm:main} and Lemma~\ref{lem:group} applied to four groups, this extends undecidability to all
$(n,f)$ with $n-f\le\mu(n)$: the largest possible size of the two smallest of four nonempty groups partitioning $[n]$
is exactly $\mu(n)$. We only sketch this in Appendix~\ref{app:half}; a full proof requires a careful treatment of the
comb embedding and is left for the full version.
\end{remark}

\section{Decidable cases}\label{sec:contrast}

\begin{proposition}\label{prop:fixed}
For fixed $r$, $\Byz(r)$ is decidable.
\end{proposition}
(The proof is in Appendix~\ref{app:deferred}.)

\begin{proposition}\label{prop:ngt3f}
If $n>3f$, a task is solvable iff for every input vector $x\in I^n$ there is $o\in O^n$ with $\Delta_C(x_C,o_C)$ for
all $C$ with $|C|\ge n-f$. In that case $f+1$ rounds suffice. In particular, solvability is decidable.
\end{proposition}
(The proof is in Appendix~\ref{app:deferred}.)

For $n\le2$, every connected covering of $K_n$ is $K_n$ itself, so $\CA_n(r)$ is a finite CSP and solvability is
decidable. For $n=3$, coverings of $K_3$ are cycles and bi-infinite paths. We believe that $\CA_3$ reduces to constant-time
solvability of an LCL with inputs on cycles, which is decidable~\cite[Theorem 9]{BalliuEtAl19paths}. We do not claim this
here, since the reduction requires handling the triangle constraints and the repeated names, and it is not needed for our
main results. In summary, solvability is decidable for $n\le2$ and for $n>3f$ and undecidable for $n\ge5$,
$f\ge n-\beta(n)$. The remaining cases with $n\ge3$, $f\ge n/3$, and (for $n\ge5$) $f<n-\beta(n)$ are open, apart from the sketch in
Remark~\ref{rem:half}.

\section{Discussion and open problems}\label{sec:open}

\begin{itemize}[leftmargin=*]
\item \emph{Regular trees.} Our input-free construction uses vertices of degrees $1$, $2$, and $3$ to encode the inputs.
Decidability remains open for trees in which all non-leaf vertices have the same degree, where this kind of encoding is
not available; see~\cite{BalliuEtAl22regular}.
\item \emph{Certificates.} By Theorem~\ref{thm:main}, no recursively enumerable system of finite certificates can
capture all $\omega(1)$ lower bounds for LCLs on trees. It would be interesting to identify natural
subclasses, such as problems with few output labels, small checking radius, or specific formalisms, where
certificates are complete; bounding the input alphabet is not enough, by Theorem~\ref{thm:main}.
\item \emph{Byzantine tasks.} Is solvability decidable for $n\ge3$, $f\ge n/3$, and (for $n\ge5$) $f<n-\beta(n)$, e.g.,
for $(4,2)$, $(5,2)$, $(6,3)$, $(7,3)$? Our characterization uses messages of unbounded size; the case of bounded
messages, and randomized protocols, are open as well.
\item \emph{Automatic protocol design.} Theorem~\ref{thm:byz} shows that any automatic designer of fault-tolerant
synchronous protocols must be incomplete: it may search for protocols with increasing numbers of rounds, and it is
optimal in the number of rounds whenever it succeeds, but it cannot always certify impossibility.
\end{itemize}

\begin{acks}
\textbf{Use of AI tools.} In accordance with the PODC 2027 policy, we disclose that AI agents (Anthropic Claude,
OpenAI Codex, and Google Gemini) were used by the author as supporting tools in the methodological, analytical, and
technical parts of this research. They were employed for the preliminary literature review, running auxiliary
computational experiments, and exploring and refining individual fragments of proofs and constructions (including an
initial sketch of the self-certifying colors idea in Section~\ref{sec:lift}).

The core intellectual contribution, formulation of research objectives, selection of strategic directions (including
the decision to pursue Question~1 directly), as well as the final assembly and refinement of the proofs belong to the
author. The author personally guided the agents' workflow, formulated hypotheses, corrected errors in the models'
reasoning, and adapted the proposed constructions to fit the overall architecture of the paper. All intermediate
results underwent multi-stage verification under the author's supervision---through independent computational tests
with negative controls, cross-audits, and mandatory manual verification of every external theorem against its primary
sources. The author takes full responsibility for the content and accuracy of the work.
\end{acks}

\bibliographystyle{ACM-Reference-Format}
\bibliography{refs}

\appendix

\section{Deferred proofs}\label{app:deferred}

\paragraph{Proof of Proposition~\ref{prop:colors}.}
$\Phi^2\equiv0$: a nonzero cell after one step requires the window $111$ (giving $2$) or $212$ (giving $1$), and in
$\Phi(\xi)$ a $1$ arises only from $212$ in $\xi$, which forces its neighbors in $\Phi(\xi)$ to be computed from windows
containing $2$ in the middle position, hence to be $0$. So no window $111$ or $212$ appears in $\Phi(\xi)$.
For the lower bound, assign targets on the cone of~$g$: the target $2$ requires the children targets $(1,1,1)$, and the
target $1$ requires $(2,1,2)$. Starting from target $2$ at $g$, this assigns a target in $\{1,2\}$ to every cone vertex of
every depth. Fix $r$, let $d=r+1$, put the targets of layer $d$ as letters on the cone copies of layer $d$, and $\st$
on the layers above. Without colors, every star of the cone above layer $d$ has children of a single type, so its value
is forced by $\delta$, and the value at $g$ is $2$. If instead layer $d$ carries the letter $0$ everywhere, the forced value
at $g$ is $0$. The two inputs agree on $B_r(g)$, so no rule of radius $r$ exists. With colors this input is harmless,
because the copies of a grid cell in layer $d$ carry different letters and hence different views.

\paragraph{Proof of Proposition~\ref{prop:fixed}.}
By Theorem~\ref{thm:cover}, it suffices to decide $\CA_n(r)$. The candidate rules form a finite set. By the proof of Theorem~\ref{thm:cover} (Appendix~\ref{app:cover}), the
$r$-views of a clique with label set $C$ in any covering coincide with the $r$-views of the core of the ``free'' covering
$\mathcal{H}_C$ (the clique on $C$ with private trees attached) under suitable inputs. So it suffices to check each
candidate rule on the finitely many inputs on the radius-$r$ fragment of $\mathcal{H}_C$, for each $C$. Take the fragment of radius $r$ around $K$ in which every vertex at distance at most $r-1$ from $K$ already has full
degree $n-1$. It extends to a finite covering by equalizing the color classes and completing the partial matchings
between them (Appendix~\ref{app:cover}). New edges are incident only to vertices at distance at least $r$ from $K$,
so the $r$-views of $K$ do not change.

\paragraph{Proof of Proposition~\ref{prop:ngt3f}.}
($\Leftarrow$) Run interactive consistency~\cite{PeaseShostakLamport80,LamportShostakPease82}. All correct processes
obtain a common vector that agrees with the true inputs on $C$, and each outputs its coordinate of a fixed witness $o$
for that vector.
($\Rightarrow$) Let $o$ be the outputs of the failure-free execution on $x$. For any $C$, the execution in which
$[n]\setminus C$ is faulty but behaves correctly is identical to it.

\paragraph{Proof of Lemma~\ref{lem:compile}.}
If $w=sw'$ is reduced, (ii) on the edge $\{g,gs\}$ gives $T_g(w)=T_{gs}(w')$. By induction on $|w|$, $T_g(w)=T_{gw}(1)$,
which by (i) equals $(x(gw),y(gw))$. Then (iii) is exactly the constraint of $\Pi$ at $g$. Conversely, a rule of radius
$r$ for $\Pi$ yields truthful tables with a rule of radius $r+\rho$, and extracting $T(1)$ does not increase the radius.

\paragraph{Proof of Theorem~\ref{thm:dichotomy}.}
Upper bound $O(\log^*n)$ for every $\delta$: consider, inside each (decoded) active component, the graph in which $g$ and $go$
are adjacent for $o\in\Offs$. Its maximum degree is at most $\nu=6$, and adjacent vertices are within physical distance
$\ell_{\mathrm{off}}=8$ in $\Lam_\delta$ and $22\,\ell_{\mathrm{off}}$ in $\Lam_\delta^*$. A proper coloring of this graph
with $\nu+1$ colors can be computed in $O(\log^*n)$ rounds~\cite{Linial92}. Output these colors, $y=x$ at letters, and
$y=0$ at stars. At every vertex $g$ where a constraint applies, each compared pair $(gu,gv)$ is an edge of this graph,
since $gv=gu\cdot u^{-1}v$, so its colors differ and $\ok(g)$ fails. Hence (T1) and (T2) hold, and (T3) never applies.
By Theorems~\ref{thm:lift}, \ref{thm:inputs} and~\ref{thm:main} (more precisely, by the equivalences in their proofs), the
complexity is $O(1)$ iff $\delta$ is nilpotent. Otherwise it is $\omega(1)$, hence $\Omega(\log^*n)$
by~\cite[Theorem 3.11]{GrunauRozhonBrandt22}.

\section{Proof of Theorem~\ref{thm:cover}}\label{app:cover}

\paragraph{Views on the universal cover.}
Vertices of $\Tr_n$ at distance $\le r$ from a vertex $v$ correspond bijectively to non-backtracking label walks of
length $\le r$ from $\lambda(v)$. Here a walk $p_0p_1\dots p_\ell$ has $p_i\neq p_{i+1}$ and $p_i\neq p_{i+2}$. Hence
the view of radius $r$ is the input pattern on the $r$-ball of $\Tr_n$ around a lift of~$v$.

\paragraph{$\Byz(r)\Rightarrow\CA_n(r)$.}
Let $P$ be an $r$-round protocol. Given a covering $\mathcal{H}$ with inputs, run at every vertex $v$ a copy of the
program of process $\lambda(v)$. Its channel from label $p$ is connected to the unique neighbor of $v$ with label~$p$.
\begin{itemize}[leftmargin=*]
\item \emph{The output is a function of the view.} Lifting the run to $\Tr_n$ preserves states round by round, since
each vertex keeps its input and one channel per label. On a tree, the causal past of a vertex within $r$ rounds is
contained in its $r$-ball. Messages that return immediately along the same edge correspond to the same tree vertex.
Hence the output is a function $F$ of the view.
\item \emph{$F$ solves the task.} Let $K$ be a clique with $C=\lambda(K)$, $|C|\ge n-f$. Consider the execution of $P$
on $K_n$ in which the processes in $C$ are correct with the inputs on $K$. For a correct receiver $u\in K$, each
faulty process $b\notin C$ sends exactly what the $b$-neighbor of $u$ in $\mathcal{H}$ sends in the covering run;
Byzantine processes may send different messages to different receivers. Messages between correct processes are
genuine, and they agree with the covering run because the $p$-neighbor of $u\in K$ for $p\in C$ lies in $K$. By
induction on rounds, the states of $C$ coincide with those of $K$ in the covering run. So the outputs on $K$ are the
outputs of a legal execution, and $\Delta_C$ holds. Subcliques are handled in the same way.
\end{itemize}

\paragraph{$\CA_n(r)\Rightarrow\Byz(r)$.}
Let $F$ be a cover rule of radius $r$.

\emph{The protocol.} Each process $p$ maintains a table $V_p$ indexed by non-backtracking walks starting at $p$, with
$V_p(p)=x_p$. In round $t$, process $q$ sends to each $p$ the entries $V_q(q,w)$ for all non-backtracking walks $(q,w)$ of length
$t-1$ such that $(p,q,w)$ is non-backtracking; for $t=1$ this is $V_q(q)=x_q$. Process $p$ stores the received entry as $V_p(p,q,w)$, replacing missing or
malformed entries by a fixed $i_*\in I$. After $r$ rounds, $p$ outputs $F(p,V_p)$. For correct $p,q$ we have
$V_p(p,q,w)=V_q(q,w)$.

\emph{The covering $\mathcal{H}_C$.} Fix an execution with correct set $C$ and build:
\begin{itemize}[leftmargin=*]
\item a core clique $K_C$ with one vertex per label in $C$;
\item at each core vertex $c$ and for each label $b\notin C$, a private neighbor $\langle c,b\rangle$;
\item below every non-core vertex, recursively, fresh children for all labels except its own label and that of its parent.
\end{itemize}
This is a covering of $K_n$, and non-backtracking walks that leave the core never return to it.

\emph{Inputs on $\mathcal{H}_C$.} Each walk from a core vertex $p$ either stays in the core or has the form
(core prefix ending at $c$)$\cdot s$ with $s=(c,b,\dots)$ leaving the core. In the first case, the forwarding
equalities give $V_p(\text{walk})=x_{\text{end}}$. In the second case they give $V_p(\text{walk})=V_c(s)$. For every such $s$ of length at most $r$, assign to the end vertex of $s$ the input $V_c(s)$; this value already
includes the replacement by $i_*$ of missing or malformed entries. Distinct $s$ end at distinct vertices, so this is
well defined. Assign the true inputs to the core and arbitrary inputs at distance more than $r$ from the core.

\emph{Conclusion.} Every correct $p$ now has exactly the view of its core vertex in $\mathcal{H}_C$. The core is a
clique of size $\ge n-f$, so $F$ yields $\Delta_C$.

\paragraph{Finite coverings.}
For fixed $r$, only the finite part of $\mathcal{H}_C$ within distance $r$ of the core matters. Pad all color classes to
equal size, then complete the partial matching between every pair of colors to a perfect one. This gives a finite
covering that contains the fragment, so finite coverings suffice.

\section{Proof of Lemma~\ref{lem:group}}\label{app:group}

Fix a representative in each group. For a set $C'\subseteq[n]$ that is a union of whole groups containing at least
$n_0-f_0$ groups, let $\Delta'_{C'}$ be $\Delta_C$ evaluated on the representatives, where $C$ is the set of groups in
$C'$. For all other $C'$, let $\Delta'_{C'}$ be true.
\begin{itemize}[leftmargin=*]
\item \emph{From $\tau$ to $\tau'$.} The representatives run the protocol for $\tau$, and the other processes output
arbitrarily. When $\Delta'_{C'}$ is nontrivial, the correct set $C'$ is a union of at least $n_0-f_0$ groups, so the
faulty processes lie in the remaining at most $f_0$ groups, and at most $f_0$ representatives are faulty.
\item \emph{From $\tau'$ to $\tau$.} Each original process simulates its whole group: its own input goes to the
representative and fixed inputs go to the other members. Intra-group messages are simulated locally, and inter-group
messages are multiplexed. A Byzantine original process yields an arbitrarily behaving group. Any $f_0$ groups have at
most $f$ members, so the simulated execution is legal for $\tau'$, and the correct set is a union of at least
$n_0-f_0$ groups.
\end{itemize}

\section{Sketch for Remark~\ref{rem:half}}\label{app:half}

For $f=n-2$, only pairs are constrained (put $\Delta_C$ true for $|C|\ge3$), and by Appendix~\ref{app:cover} a cover
rule must satisfy the pair constraints on all edges of $\Tr_n$ for all inputs.

\emph{Upper direction.} Pair constraints on $\Tr_n$ reduce to an LCL on finite trees of maximum degree $n-1$: the
colors become inputs, and only edges whose colors are locally injective are checked. The identifiers are removed as in
Lemma~\ref{lem:local2rule}, using a left-invariant order on the free kernel of the coloring. Small active components
are treated with their actual size.

\emph{Lower direction.} Identify the colors of $K_n$ with $\Z_n$. A step of a walk in $\Tr_n$ is then a nonzero
increment $j\in\Z_n$, and words such as $1^i2$ below are sequences of increments, not of colors. An arbitrary
bounded-degree tree with inputs is embedded into $\Tr_n$, $n\ge4$, by ``combs''.
Each node of degree at most $d$ becomes a comb $1^i2$ with $2d$ teeth for incoming and outgoing ports. Edges become
paths $1^t$ with $t\equiv d+q-p\pmod n$, oriented by comparing identifiers. With this choice, every connecting word lies in the kernel
of the coloring, so all node centers receive the same color, and each node can construct its own view without
symmetry breaking.

Composing with Theorem~\ref{thm:main} gives undecidability for $(n,n-2)$, $n\ge4$. Lemma~\ref{lem:group} with four
groups extends it to $n-f\le\mu(n)$: the two smallest groups must contain at least $n-f$ processes, and the
maximum of their size over partitions into four nonempty groups is $\mu(n)$.

\end{document}